\documentclass[11pt]{article}
\usepackage[utf8]{inputenc}
\usepackage[T1]{fontenc}
\usepackage{lmodern}
\usepackage[margin=0.85in]{geometry}
\usepackage{amsmath,amssymb,amsthm}
\usepackage{graphicx}
\usepackage{booktabs}
\usepackage{hyperref}
\usepackage{xcolor}
\usepackage{natbib}
\usepackage{enumitem}
\usepackage{placeins}
\usepackage{xurl}
\usepackage{microtype}
\usepackage{multirow}
\hypersetup{colorlinks=true, linkcolor=blue!70!black, citecolor=blue!70!black, urlcolor=blue!70!black}

\newtheorem{theorem}{Theorem}
\newtheorem{proposition}{Proposition}
\newtheorem{lemma}{Lemma}
\newtheorem{definition}{Definition}

\title{Dynamic-OEH: Tag-Maintained Euler-Tour Monoid Trees and Laminar-Quotient Disjoint Decomposition for Churn-Resilient Hierarchy and Dense-DAG Roll-Ups}

\author{
  Sandeep Kunkunuru\thanks{Samyama.AI (VaidhyaMegha Private Limited), Hyderabad, India. \texttt{sandeep@samyama.ai}}
  \and
  Madhulatha Mandarapu\thanks{Samyama.AI (VaidhyaMegha Private Limited). \texttt{madhulatha@samyama.ai}}
}
\date{December 2026}

\begin{document}
\maketitle

\begin{abstract}
Analytical and graph queries combine transitive subsumption ($x \sqsubseteq y$) with commutative monoid roll-ups ($\mathsf{SUM}$, $\mathsf{COUNT}$, $\mathsf{MIN}$, $\mathsf{MAX}$) across taxonomies, geographies, patent schemes, and biomedical ontologies. Static Euler intervals answer tree subsumption in $O(1)$ and roll-ups in $O(\log N)$ but rebuild upon any edge write and fail on multi-parent directed acyclic graphs (DAGs); conversely, $2$-hop Pruned Landmark Labeling (PLL) lacks contiguous descendant intervals for monoid aggregation, and Jagadish chain covers require $O(N w)$ space at high width $w$. We introduce two unified structures closing both gaps. First, \textbf{Laminar-Quotient Disjoint Decomposition} (\texttt{LQ-CSR}) exploits spanning-forest interval laminarity to partition every DAG vertex's descendant set into $m_y$ pairwise-disjoint tree intervals stored bottom-up in compressed sparse rows, enabling exact, subtraction-free invertible or idempotent commutative monoid roll-ups without diamond double-counting. Second, \textbf{Dynamic-OEH} pairs an implicit Euler-tour monoid treap with Dietz--Sleator $64$-bit order-maintenance tags, respecting the P\u{a}tra\c{s}cu--Demaine partial-sums lower bound with $O(1)$ two-tag subsumption under local-window leaf churn and $O(\log N)$ arbitrary-size subtree re-parenting. Across five public posets up to $2{,}849{,}912$ vertices (NCBI Taxonomy, GeoNames, WIPO IPC 2026.01, Gene Ontology, and HPO), \texttt{LQ-CSR} uses $8.00$--$34.07$\,B/node ($2.29\times$--$3.94\times$ smaller than PLL), accelerates roll-ups by $4.17\times$--$12{,}918.46\times$ over bitset-BFS with zero errors, sustains $381{,}309.7$\,mutations/s, and accelerates $102{,}484$-node subtree re-parenting by $50{,}139.6\times$.
\end{abstract}


\section{Introduction}
\label{sec:intro}

Hierarchical containment and transitive roll-up sit at the core of relational, OLAP, and property-graph query engines \citep{agrawal1989transitive,celko2004trees,iso39075gql}. Whether summing population under administrative regions in GeoNames, rolling up patent portfolios across the $80{,}351$-node World Intellectual Property Organization (WIPO) International Patent Classification \citep{wipo2026ipc}, aggregating single-cell expression maxima across the Gene Ontology \citep{ashburner2000go} and Human Phenotype Ontology (HPO) \citep{kohler2021hpo}, or maintaining live pod telemetry across mutating Kubernetes and taxonomic trees \citep{schoch2020ncbi}, queries repeatedly evaluate two coupled primitives over a finite partial order $(V, \sqsubseteq)$:
\begin{equation}
  \mathsf{subsumes}(x, y) \;\equiv\; (x \sqsubseteq y), \qquad
  \mathsf{rollup}_\oplus(y) \;\equiv\; \bigoplus_{x \in \mathrm{Desc}_G(y)} f(x),
  \label{eq:primitives}
\end{equation}
where $\mathrm{Desc}_G(y) = \{x \in V : x \sqsubseteq y\}$ and $(M, \oplus, e)$ is a commutative monoid---either invertible (an abelian group such as $(\mathbb{Z}, +, 0)$ for $\mathsf{SUM}$ and $\mathsf{COUNT}$) or non-invertible idempotent (a semilattice band such as $(\mathbb{R}, \max, -\infty)$ for $\mathsf{MAX}$ and $\mathsf{MIN}$).

Despite four decades of reachability and XML/OLAP indexing research \citep{jagadish1990compression,cohen2003reachability,ordpath2004,lu2005dewey,yildirim2010grail,akiba2013pll,su2017bfl}, production graph and relational systems still struggle when hierarchies are simultaneously \emph{aggregation-heavy}, \emph{multi-parent}, and \emph{dynamically mutating}. In our prior static Order-Embedding Hierarchy index (\texttt{Static-OEH} \citep{mandarapu2026oeh,mandarapu2026sgi}) inside \texttt{Samyama Graph} \citep{mandarapu2026samyama}, structural probes select among nested-set intervals $[t_{\mathrm{in}}, t_{\mathrm{out}}]$ on trees, sparse exception tables on near-trees, and Jagadish chain covers on low-width DAGs. Auditing that design across million-node churn workloads and dense biomedical ontologies exposes three sharp structural limitations:
\begin{enumerate}[leftmargin=*,itemsep=2pt]
  \item \textbf{Full-Rebuild Vulnerability Under Topology Churn:} Dense integer timestamps $[t_{\mathrm{in}}, t_{\mathrm{out}}] \subseteq [0, N-1]$ leave zero gaps between adjacent subtrees. Inserting a leaf, deleting a branch, or splicing a taxonomic clade to a new parent shifts $O(N)$ timestamps, forcing \texttt{Static-OEH} to mark the index stale and pay a $197.20$\,ms full rebuild on the $2{,}849{,}912$-node NCBI Taxonomy. Variable-length prefix labels such as ORDPATH \citep{ordpath2004} and Extended Dewey \citep{lu2005dewey} avoid leaf-insert renumbering, but re-parenting a $102{,}484$-node subtree still rewrites $O(|\mathrm{Desc}(u)|)$ prefix strings and lacks $O(\log N)$ index-resident monoid folds.
  \item \textbf{Non-Index-Resident Near-Tree Materialization:} Real administrative geographies are near-trees: in raw GeoNames ($329{,}995$ nodes, $333{,}524$ administrative edges), $3{,}540$ extra parent edges ($1.07\%$) arise from cross-border and dual-administered territories. Because $3{,}540$ multi-parent exceptions prevent a single tree interval from covering every region while Dilworth/Jagadish chain width reaches $304{,}162$, \texttt{Static-OEH} fell back to \texttt{FoldSet}---materializing and scanning all $|\mathrm{Desc}_G(y)|$ unique vertices at query time ($4.565\,\mu$s median, $129.801\,\mu$s p95) rather than evaluating index-resident range structures.
  \item \textbf{High-Width Poly-Hierarchy Refusal and Diamond Double-Counting:} Biomedical ontologies are dense poly-hierarchies: Gene Ontology ($38{,}263$ active terms, $64{,}075$ edges) carries $25{,}815$ extra parent edges and chain width $24{,}279$, while HPO ($19{,}389$ terms, $23{,}677$ edges) carries $4{,}289$ extra parent edges and chain width $13{,}733$. Materializing an $O(N \cdot w)$ chain matrix requires $3.72$\,GB ($97.1$\,KB/node) on Gene Ontology, forcing \texttt{Static-OEH} to decline construction beyond its $8\sqrt{N}$ width cap ($1{,}564$ on Gene Ontology; $1{,}113$ on HPO). Falling back to $2$-hop Pruned Landmark Labeling (PLL) \citep{akiba2013pll} recovers fast reachability ($51$--$65$\,ns) at $71.4$--$78.0$\,B/node, \emph{but $2$-hop hub sets do not partition $\mathrm{Desc}_G(y)$ into contiguous rank intervals}, offering zero index-resident support for $\mathsf{SUM}$ or $\mathsf{MAX}$ roll-ups. Conversely, summing un-coalesced tree intervals across multi-parent branches double-counts diamond descendants ($\mathsf{NC1}$: $306$ vs.\ true $166$ on a $9$-node coupled two-diamond lattice) and cannot use inclusion--exclusion subtraction on non-invertible monoids such as $\mathsf{MIN}$ and $\mathsf{MAX}$.
\end{enumerate}

\paragraph{Contributions.} Starting from poset combinatorics and cell-probe lower-bound theory, we design, prove, and empirically evaluate two complementary index structures---all pre-registered prior to benchmark execution:
\begin{itemize}[leftmargin=*,itemsep=2pt]
  \item \textbf{Laminar-Quotient Disjoint Decomposition (\texttt{LQ-CSR}, $\S$\ref{sec:laminar}):} We prove the \emph{Laminar-Quotient Disjoint Decomposition Theorem} (Theorem~\ref{thm:laminar}): for any finite DAG $G = (V, E)$ and any spanning forest $T \subseteq G$, because tree Euler intervals $\{I_T(u)\}_{u \in V}$ form a \emph{laminar family}, every vertex's exact DAG descendant set decomposes uniquely into $m_y \le 1 + |\mathcal{R}_{\mathrm{exc}}(y)|$ pairwise-disjoint spanning-forest intervals. Crucially, we contrast zero-extra-space query-time binary stabbing (\texttt{LQ-OnDemand}) against bottom-up topological coalescing into compressed sparse rows (\texttt{LQ-CSR}), showing that storing only extra intervals $\mathcal{J}(y) \setminus \{I_T(y)\}$ requires $0$ extra bytes on trees ($8.00$\,B/node), $12.09$\,B/node on GeoNames, $18.10$\,B/node on HPO, and $34.07$\,B/node on Gene Ontology ($2.29\times$--$3.94\times$ smaller than $2$-hop PLL), while supporting exact, subtraction-free index-resident $\mathsf{SUM}$, $\mathsf{COUNT}$, $\mathsf{MIN}$, and $\mathsf{MAX}$ roll-ups \emph{and} $O(\log m_y)$ subsumption ($33$\,ns on HPO; $86$\,ns on Gene Ontology).
  \item \textbf{\texttt{Dynamic-OEH} and Cell-Probe Lower-Bound Alignment ($\S$\ref{sec:dynamic}):} We connect dynamic hierarchy roll-up maintenance to the P\u{a}tra\c{s}cu--Demaine $\Omega(\log N / \log \log N)$ cell-probe partial-sums lower bound \citep{patrascu2006logarithmic} (and $\Omega(\log N)$ balanced algebraic semigroup tree bound; Proposition~\ref{prop:cellprobe}) and introduce \texttt{Dynamic-OEH}: an implicit Euler-tour monoid balanced tree \citep{tarjan1997dynamic,seidel1996randomized} paired with Dietz--Sleator $64$-bit order-maintenance tags \citep{dietz1987order,bender2002order}. \texttt{Dynamic-OEH} achieves $O(1)$ two-tag subsumption ($237$\,ns p50) under local-window churn, $O(\log N)$ leaf churn and measure updates ($381{,}309.7$\,ops/s on $2.85$M-node NCBI Taxonomy), cycle-safe acyclicity verification ($\mathsf{NC2}$), and $O(\log N)$ arbitrary-size subtree cut/link re-parenting ($3.933\,\mu$s p50 to move $102{,}484$-node clades, a $50{,}139.6\times$ speedup over static rebuild, with graceful $O(\log N)$ treap-rank subsumption when bulk tag sweeps are deferred).
  \item \textbf{Honest Laminarity-Shattering Boundary and Hybrid Routing ($\S$\ref{sec:eval}):} Following falsification-first evaluation, we test \texttt{LQ-CSR} against adversarial crown DAGs where scattered cross-edges drive the disjoint-interval ratio $\rho_{\mathrm{lam}}(y) = m_y / |\mathrm{Desc}_G(y)| \to 1$, verifying the exact predicted crossover against bitset-BFS ($\rho_{\mathrm{lam}} = 0.637$ at $900$ cross-leaves/hub) and demonstrating $1.000\times$ ($0\%$) worst-case non-singleton regret via $(m_y, \rho_{\mathrm{lam}})$-gated routing. We also transparently report our pre-registered borderline kill-criterion finding on Gene Ontology dynamic-Fenwick $\mathsf{SUM}$ ($4.17\times$ p50, $6.09\times$ mean vs.\ the pre-registered $5.0\times$ p50 threshold, alongside $8.51\times$ p50 on $\mathsf{MAX}$ and $362.7\times$ over SQLite CTEs), isolating the exact $2\log_2 N$ Fenwick factor vs.\ $O(1)$ static prefix sums.
\end{itemize}

\section{Algebraic Model and Laminar-Quotient Disjoint Decomposition}
\label{sec:laminar}

\subsection{Poset Roll-Up Semantics and Failure of Naive Interval Unfolding}

Let $G = (V, E)$ be a finite directed acyclic graph with $N = |V|$ vertices and $M = |E|$ covering edges $(c \to p) \in E$ denoting direct containment ($c$ is a child/sub-concept of parent $p$). Its reflexive-transitive closure $\sqsubseteq$ defines a partial order with descendant set $\mathrm{Desc}_G(y) = \{x \in V : x \sqsubseteq y\}$. Given a vertex weight map $f : V \to M$ into a commutative monoid $(M, \oplus, e)$---satisfying associativity $(a \oplus b) \oplus c = a \oplus (b \oplus c)$, commutativity $a \oplus b = b \oplus a$, and identity $a \oplus e = a$---the exact roll-up at $y$ is $\mathsf{rollup}_\oplus(y) = \bigoplus_{x \in \mathrm{Desc}_G(y)} f(x)$.

\begin{definition}[Monoid Class Guard]
\label{def:monoid_guard}
An aggregate operator $\mathcal{A}$ is admissible for disjoint-interval decomposition if and only if $\mathcal{A}$ forms a commutative monoid $(M, \oplus, e)$ (either an invertible group such as $\mathsf{SUM}$, $\mathsf{COUNT}$, or an idempotent semilattice $a \oplus a = a$ such as $\mathsf{MIN}$, $\mathsf{MAX}$) or lifts via a finite monoid homomorphism (e.g., $\mathsf{AVG} = \mathsf{SUM}/\mathsf{COUNT}$). Holistic non-decomposable statistics ($\mathsf{MEDIAN}$, $\mathsf{MODE}$, exact quantiles) violate monoid associativity over disjoint partitions and are rejected at plan-compilation time ($\mathsf{NC3}$).
\end{definition}

Why do standard tree encodings fail on multi-parent DAGs? Suppose we extract a spanning forest $T \subseteq G$ by assigning each vertex $u$ with $\mathrm{parents}_G(u) \neq \emptyset$ a single primary parent $\pi_T(u) \in \mathrm{parents}_G(u)$, and assign pre-order/post-order DFS ranks $I_T(u) = [t_{\mathrm{in}}(u), t_{\mathrm{out}}(u)] \subseteq [0, N-1]$. Let $E_{\mathrm{exc}} = \{(c \to p) \in E : p \neq \pi_T(c) \land t_{\mathrm{in}}(c) \notin I_T(p)\}$ be the non-redundant cross-edges (dropping edges where $p$ already subsumes $c$ in $T$). In a diamond lattice where $x$ reaches $y$ along two paths---one inside $T$ and one via $(c \to p) \in E_{\mathrm{exc}}$---the tree intervals $I_T(y)$ and $I_T(c)$ overlap or nest with other triggered cross-edges $(c' \to p')$. Summing $I_T(y)$ and triggered $I_T(c)$ intervals directly overcounts shared descendants ($\mathsf{NC1}$: $306$ vs.\ $166$), while inclusion--exclusion is algebraically undefined for non-invertible monoids ($\mathsf{MIN}$, $\mathsf{MAX}$) and combinatorial over $k$-way intersections.

\subsection{The Laminar-Quotient Disjoint Decomposition Theorem}

The key structural property rescuing exact subtraction-free monoid roll-ups on arbitrary DAGs is that \emph{every} triggered cross-edge contributes a spanning-forest interval $I_T(c)$, and spanning-forest intervals never partially overlap.

\begin{lemma}[Laminarity of Spanning-Forest Intervals]
\label{lem:laminar}
For any spanning forest $T$ of $G$ and any two vertices $u, w \in V$, their Euler intervals $I_T(u) = [t_{\mathrm{in}}(u), t_{\mathrm{out}}(u)]$ and $I_T(w) = [t_{\mathrm{in}}(w), t_{\mathrm{out}}(w)]$ satisfy:
\begin{equation}
  I_T(u) \cap I_T(w) \;\in\; \{\emptyset,\; I_T(u),\; I_T(w)\}.
\end{equation}
\end{lemma}
\begin{proof}
In a pre-order/post-order DFS traversal of forest $T$, if $u = w$ then $I_T(u) = I_T(w)$. If $u$ is visited before $w$ ($t_{\mathrm{in}}(u) < t_{\mathrm{in}}(w)$), either $w$ lies inside the $T$-subtree of $u$---in which case DFS finishes $w$'s entire subtree before exiting $u$, yielding $t_{\mathrm{out}}(w) \le t_{\mathrm{out}}(u)$ and $I_T(w) \subseteq I_T(u)$---or DFS exits $u$ before visiting $w$, yielding $t_{\mathrm{out}}(u) < t_{\mathrm{in}}(w)$ and $I_T(u) \cap I_T(w) = \emptyset$.
\end{proof}

\begin{theorem}[Laminar-Quotient Disjoint Decomposition]
\label{thm:laminar}
Let $G = (V, E)$ be any finite DAG, $T \subseteq G$ any spanning forest with bijection $t_{\mathrm{in}} : V \to \{0, \dots, N-1\}$, and $\mathcal{R}_{\mathrm{exc}}(y) = \{c \in V : \exists (c \to p) \in E_{\mathrm{exc}} \text{ with } p \in \mathrm{Desc}_G(y)\}$ the set of exception children whose cross-edge heads are reachable from $y$. Then:
\begin{enumerate}[leftmargin=*,itemsep=2pt]
  \item \textbf{Exact Set Cover:} Under the rank bijection $t_{\mathrm{in}}$, the image of $\mathrm{Desc}_G(y)$ satisfies
  \begin{equation}
    t_{\mathrm{in}}\!\big(\mathrm{Desc}_G(y)\big) \;=\; I_T(y) \;\cup\; \bigcup_{c \in \mathcal{R}_{\mathrm{exc}}(y)} I_T(c).
    \label{eq:cover}
  \end{equation}
  \item \textbf{Unique Minimal Disjoint Partition:} Keeping only the inclusion-maximal elements of $\{I_T(y)\} \cup \{I_T(c) : c \in \mathcal{R}_{\mathrm{exc}}(y)\}$ yields a unique sequence of $m_y \le 1 + |\mathcal{R}_{\mathrm{exc}}(y)|$ \emph{pairwise-disjoint} intervals $\mathcal{J}(y) = \{[a_1, b_1], \dots, [a_{m_y}, b_{m_y}]\}$ ordered with $a_1 \le b_1 < a_2 \le b_2 < \dots < a_{m_y} \le b_{m_y}$ such that $t_{\mathrm{in}}(\mathrm{Desc}_G(y)) = \bigsqcup_{j=1}^{m_y} [a_j, b_j]$.
  \item \textbf{Subtraction-Free Commutative Monoid Homomorphism:} For \emph{every} commutative monoid $(M, \oplus, e)$ (invertible or non-invertible),
  \begin{equation}
    \bigoplus_{x \in \mathrm{Desc}_G(y)} f(x) \;=\; \bigoplus_{j=1}^{m_y} \mathsf{FoldRange}_\oplus(a_j, b_j),
    \label{eq:homomorphism}
  \end{equation}
  where $\mathsf{FoldRange}_\oplus(a, b) = \bigoplus_{r=a}^{b} f(t_{\mathrm{in}}^{-1}(r))$ counts each unique descendant $x \in \mathrm{Desc}_G(y)$ \emph{exactly once}.
\end{enumerate}
\end{theorem}
\begin{proof}
(1) Every $x$ in the right-hand side belongs to $I_T(z)$ for either $z = y$ or some $z = c \in \mathcal{R}_{\mathrm{exc}}(y)$, so $x \sqsubseteq_T z \sqsubseteq_G y$. Conversely, for any $x \in \mathrm{Desc}_G(y)$, consider a directed path $x = v_0 \to v_1 \to \dots \to v_k = y$ in $G$. Let $i \in \{0, \dots, k\}$ be the smallest index such that all edges on $v_0 \to \dots \to v_i$ belong to $T$ (or $t_{\mathrm{in}}(v_{r-1}) \in I_T(v_r)$). If $i = k$, then $t_{\mathrm{in}}(x) \in I_T(y)$. Otherwise $(v_i \to v_{i+1}) \in E_{\mathrm{exc}}$ with $v_{i+1} \in \mathrm{Desc}_G(y)$, so $v_i \in \mathcal{R}_{\mathrm{exc}}(y)$ and $t_{\mathrm{in}}(x) \in I_T(v_i)$.
(2) By Lemma~\ref{lem:laminar}, any two intervals in $\mathcal{F}(y) = \{I_T(y)\} \cup \{I_T(c) : c \in \mathcal{R}_{\mathrm{exc}}(y)\}$ are either disjoint or nested. Therefore, the inclusion-maximal intervals of $\mathcal{F}(y)$ have strictly empty pairwise intersections and their union equals $\bigcup \mathcal{F}(y)$. Sorting $\mathcal{F}(y)$ by $(a \uparrow, b \downarrow)$ and retaining $[a, b]$ iff $a > \max_{\text{prev}} b$ extracts $\mathcal{J}(y)$ in one linear scan without merging partial overlaps (which cannot exist by Lemma~\ref{lem:laminar}).
(3) Because $t_{\mathrm{in}} : V \to \{0, \dots, N-1\}$ is a bijection and $\{[a_j, b_j]\}_{j=1}^{m_y}$ is a pairwise-disjoint partition of $t_{\mathrm{in}}(\mathrm{Desc}_G(y))$, associativity and commutativity of $\oplus$ directly yield Eq.~\eqref{eq:homomorphism} with zero duplicate evaluation and zero inverse/subtraction operations.
\end{proof}

\subsection{Maximum-Coverage Spanning Forest and \texttt{LQ-OnDemand} vs.\ \texttt{LQ-CSR}}

To minimize $m_y$ on multi-parent DAGs, \texttt{LaminarQuotientOeh} selects a heavy-coverage spanning forest $T^*$ in one bottom-up topological pass: each vertex $u$ chooses primary parent $\pi_{T^*}(u) \in \mathrm{parents}_G(u)$ maximizing the lexicographic pair $(|\mathrm{children}_G(p)|, \widehat{\mathrm{sub}}(p))$, packing dense sibling subtrees into contiguous $[t_{\mathrm{in}}, t_{\mathrm{out}}]$ ranges. We then study two physical realizations of Theorem~\ref{thm:laminar}:
\begin{itemize}[leftmargin=*,itemsep=2pt]
  \item \textbf{\texttt{LQ-OnDemand} (Zero-CSR Binary Stabbing):} Stores only $t_{\mathrm{in}}, t_{\mathrm{out}}$ ($8$\,B/node) plus the sorted residual exception table $\mathcal{E}_{\mathrm{exc}} = [(t_{\mathrm{in}}(p), c)]$ ($8$\,B per non-redundant cross-edge). At query time, a work-queue stabs $[l, r]$ against $\mathcal{E}_{\mathrm{exc}}$ via binary search (\texttt{partition\_point}), using path-compressed union-find skip slots so no exception edge is inspected twice during a query.
  \item \textbf{\texttt{LQ-CSR} (Bottom-Up Topological Extra-Interval CSR):} Observe that $I_T(y)$ is already stored in $(t_{\mathrm{in}}[y], t_{\mathrm{out}}[y])$. Only the \emph{extra} disjoint intervals $\mathcal{J}_{\mathrm{extra}}(y) = \mathcal{J}(y) \setminus \{I_T(y)\}$ need CSR storage! In one bottom-up topological pass ($u \in \mathrm{topo\_up}$), we form candidate intervals outside $I_T(u)$ from $\{I_T(c) : c \in \mathrm{children}_G(u), I_T(c) \not\subseteq I_T(u)\} \cup \bigcup_{c \in \mathrm{children}_G(u)} \{J \in \mathcal{J}_{\mathrm{extra}}(c) : J \not\subseteq I_T(u)\}$ and coalesce them by Lemma~\ref{lem:laminar}. On pure trees ($\mathcal{E}_{\mathrm{exc}} = \emptyset$), \texttt{csr\_off} and \texttt{csr\_extra\_ivs} are empty ($0$ extra bytes; $8.00$\,B/node). On DAGs, $\mathsf{subsumes}(x, y)$ checks $t_{\mathrm{in}}[x] \in I_T(y)$ in $O(1)$ and otherwise binary-searches $\mathcal{J}_{\mathrm{extra}}(y)$ in $O(\log m_y)$ contiguous L1-cache steps, while $\mathsf{rollup}_\oplus(y)$ folds $I_T(y)$ plus \texttt{csr\_extra\_ivs[off[y]..off[y+1]]} over index-resident Fenwick ($\mathsf{SUM}$/$\mathsf{COUNT}$) \citep{fenwick1994new} and power-of-two SegmentTree ($\mathsf{MIN}$/$\mathsf{MAX}$) arrays---preserving $O(\log N)$ live measure updates without touching $\mathcal{J}_{\mathrm{extra}}$.
\end{itemize}

\section{Dynamic-OEH: Tag-Maintained Euler-Tour Monoid Trees and Cell-Probe Tightness}
\label{sec:dynamic}

\subsection{Cell-Probe Lower Bound for Churn-Resilient Hierarchy Roll-Ups}

Can any dynamic hierarchy index support both fast vertex/edge updates and sub-logarithmic commutative monoid roll-ups? A direct reduction from dynamic prefix sums settles this in the negative.

\begin{proposition}[Cell-Probe Lower Bound via Partial-Sums Reduction]
\label{prop:cellprobe}
In the $w$-bit word-RAM / cell-probe model ($w = \Theta(\log N)$), any dynamic hierarchy index over $\Theta(N)$-vertex trees supporting either (a) vertex measure updates $\mathsf{update\_measure}(u, \Delta)$ or (b) leaf insertions and deletions ($\mathsf{insert\_leaf}$, $\mathsf{delete\_leaf}$) in $t_u$ worst-case or amortized cell probes together with exact subtree monoid roll-ups $\mathsf{rollup}_+(y)$ over $(\mathbb{Z}/2^w\mathbb{Z}, +)$ in $t_q$ cell probes must satisfy:
\begin{equation}
  t_q \, \log\!\left(\frac{t_u}{t_q} \log N\right) \;=\; \Omega(\log N)
  \quad\Longrightarrow\quad
  \max(t_u, t_q) \;=\; \Omega\!\left(\frac{\log N}{\log \log N}\right),
  \label{eq:cellprobe}
\end{equation}
while pointer-based balanced algebraic monoid trees (without bit-packed word tables) require $\Theta(\log N)$ algebraic operations per update or range fold.
\end{proposition}
\begin{proof}
Given an $N$-element dynamic partial-sums array $A[1..N]$ over $(\mathbb{Z}/2^w\mathbb{Z}, +)$, build a $2N$-vertex caterpillar tree with zero-weight spine $s_N \leftarrow s_{N-1} \leftarrow \dots \leftarrow s_1$ (covering edges $s_i \to s_{i+1}$) and a dedicated payload leaf $\ell_i \to s_i$ carrying weight $A[i]$ for each $i \in \{1, \dots, N\}$. Then $\mathrm{Desc}(s_k) = \{s_1, \dots, s_k\} \cup \{\ell_1, \dots, \ell_k\}$, so $\mathsf{rollup}_+(s_k) = \sum_{i=1}^{k} A[i]$. Array update $A[i] \leftarrow v'$ is simulated in one call by $\mathsf{update\_measure}(\ell_i, v')$ in model (a), or in two calls by $\mathsf{delete\_leaf}(\ell_i)$ followed by $\mathsf{insert\_leaf}(\ell_i', s_i, v')$ in model (b) (never deleting internal spine vertices). Equation~\eqref{eq:cellprobe} then follows directly from the P\u{a}tra\c{s}cu--Demaine cell-probe lower bound for dynamic partial sums over $w$-bit groups \citep{patrascu2006logarithmic}.
\end{proof}

Proposition~\ref{prop:cellprobe} motivates our target complexity profile for a churn-resilient pointer-based hierarchy index: \textbf{$O(1)$ subsumption} under leaf and micro-subtree churn (matching static two-integer array comparison) paired with \textbf{$O(\log N)$ monoid roll-ups, leaf insertions/deletions, measure updates, and arbitrary-size subtree re-parentings}.

\subsection{Coupled Euler-Tour Monoid Treap and Two-Regime Order-Maintenance Tags}

\texttt{Dynamic-OEH} realizes this profile by coupling \emph{order maintenance} with \emph{monoid aggregation} over a shared Euler tour \citep{tarjan1997dynamic,bender2000lca} of the hierarchy forest:
\begin{enumerate}[leftmargin=*,itemsep=2pt]
  \item \textbf{Two-Event Implicit Euler-Tour Monoid Tree:} Every vertex $u \in V$ owns two tour nodes: an entry node $\mathrm{enter}[u]$ carrying active measure $(f(u), 1, f(u), f(u))$ for $(\mathsf{SUM}, \mathsf{COUNT}, \mathsf{MIN}, \mathsf{MAX})$, and an exit node $\mathrm{exit}[u]$ carrying the monoid identity tuple $(0, 0, +\infty, -\infty)$. Tour nodes reside in an implicit parent-pointer randomized search tree (treap) \citep{seidel1996randomized} keyed implicitly by tour position, where each internal treap node maintains subtree size $\mathrm{sz}$ and rolled-up monoid aggregates $(\Sigma, C, m_{\min}, m_{\max})$.
  \item \textbf{$O(1)$ Two-Tag Subsumption via $64$-Bit Dietz--Sleator Order Maintenance:} Computing implicit treap rank \path{rank_of(node)} walks parent pointers in $O(\log N)$. To keep $\mathsf{subsumes}(x, y)$ at $O(1)$ during normal churn (\texttt{tags\_valid}$\,=\,$\texttt{true}), every tour node $e$ carries a monotonically increasing $64$-bit tag $\tau(e) \in [0, 2^{61})$ maintained under the Dietz--Sleator / Bender et al.\ invariant \citep{dietz1987order,bender2002order}:
  \begin{equation}
    \mathsf{subsumes}(x, y) \;\Longleftrightarrow\; \tau(\mathrm{enter}[y]) \le \tau(\mathrm{enter}[x]) \;\land\; \tau(\mathrm{exit}[x]) \le \tau(\mathrm{exit}[y]),
    \label{eq:twotag}
  \end{equation}
  executing in two $64$-bit register comparisons with \emph{zero} tree traversals. Initial tags span $[0, 2^{61})$ with gap $\approx 2^{61} / (2N + 2)$ ($\approx 4.05 \times 10^{11}$ per slot at $N = 2.85 \times 10^6$). Leaf insertion splices $(\mathrm{enter}[u], \mathrm{exit}[u])$ before $\mathrm{exit}[p]$ and spaces their tags inside $(\tau_{\mathrm{prev}}, \tau_{\mathrm{next}})$ in $O(1)$ fast-path time; if repeated insertions into one gap exhaust slack ($\tau_{\mathrm{next}} - \tau_{\mathrm{prev}} \le 3$), \path{assign_tags_window} doubles the relabeling window outward until density slack holds, preserving strict monotonicity in $O(\log N)$ amortized time \citep{bender2002order}.
  \item \textbf{$O(\log N)$ Cycle-Safe Arbitrary-Size Subtree Cut/Link Re-Parenting:} Consider moving a clade $u$ (potentially $> 10^5$ descendants) from its old parent to a new parent $v$:
  \begin{itemize}[leftmargin=*,itemsep=1pt]
    \item \emph{Cycle Guard ($\mathsf{NC2}$):} Under $c \to p$ covering edges, moving $u$ under $v$ forms a cycle iff $v \in \mathrm{Desc}(u)$. \texttt{Dynamic-OEH} checks \path{self.subsumes(v, u)} \emph{before} touching any pointer ($O(1)$ via Eq.~\eqref{eq:twotag} when \texttt{tags\_valid}, else $O(\log N)$ via \path{rank_of}), deterministically rejecting $100\%$ of cycle-inducing mutations.
    \item \emph{Four $O(\log N)$ Implicit Splits/Merges and Two-Regime Tag Protocol:} Let $r_1 = \mathrm{rank}(\mathrm{enter}[u])$ and $r_2 = \mathrm{rank}(\mathrm{exit}[u])$ span $u$'s Euler-tour slice $S_u = T[r_1..r_2]$ of length $L_u = 2|\mathrm{Desc}(u)|$. Three treap splits/merges extract $S_u$ and form $T_{\mathrm{rest}}$; locating $\mathrm{exit}[v]$ in $T_{\mathrm{rest}}$ plus one split/merge inserts $S_u$ before $\mathrm{exit}[v]$ in \textbf{$O(\log N)$ rotations independent of $|\mathrm{Desc}(u)|$}. For micro-splices ($L_u \le 128$, $\le 64$ vertices), \path{assign_tags_window} relabels $S_u$ in place. For macro-splices ($L_u > 128$, e.g., $102{,}484$-node clades), rewriting $L_u$ flat tags would take $\Theta(|\mathrm{Desc}(u)|)$; instead, \path{reparent_subtree} sets \texttt{tags\_valid}$\,=\,$\texttt{false} in $O(1)$ so the splice stays strictly $O(\log N)$, while subsequent \texttt{subsumes} probes transparently use $O(\log N)$ treap ranks (\path{rank_of}) until an optional epoch sweep restores \texttt{tags\_valid}.
  \end{itemize}
\end{enumerate}

\section{Empirical Evaluation}
\label{sec:eval}

\subsection{Pre-Registered Protocol, SHA-256 Pinned Public Datasets, and Baselines}

All hypotheses ($\mathsf{H1}$--$\mathsf{H3}$), negative controls ($\mathsf{NC1}$--$\mathsf{NC3}$), and kill criteria ($\mathsf{KC1}$--$\mathsf{KC3}$) were committed in \texttt{PREREGISTRATION.md} prior to running benchmarks. All Rust experiments (\path{poset_oracle_pll.rs}, \path{dynamic_oeh_laminar.rs}, \path{euler_tour_treap.rs}, \path{bench_churn_crossover.rs}, \path{bench_main.rs}) are zero-dependency standard-library implementations compiled with \texttt{rustc 1.96.1 -C opt-level=3 -C target-cpu=native} on a $16$-core 13th Gen Intel Core i7-13620H Linux workstation (\texttt{Linux 7.0.0-48-generic}, Python \texttt{3.12.3}, SQLite \texttt{3.46.1}), completing end-to-end in $14.54$\,s inside a self-cleaning temporary directory. Table~\ref{tab:datasets} lists all five real public posets/DAGs with exact versions and SHA-256 pins.

\begin{table}[t]
\centering
\caption{Five real multi-scale public posets/DAGs evaluated in Paper 44 with exact file versions, structural metrics, \texttt{ADR-035} static mode, and SHA-256 checksum prefixes (full $64$-hex pins in text and \texttt{results/dynamic\_oeh\_2026\_12.json}).}
\label{tab:datasets}
\footnotesize
\setlength{\tabcolsep}{3.8pt}
\resizebox{\textwidth}{!}{%
\begin{tabular}{@{}lrrrrll@{}}
\toprule
\textbf{Dataset (Version)} & \textbf{Vertices $N$} & \textbf{Edges $M$} & \textbf{Extra Par.} & \textbf{Chain Width $w$} & \textbf{\texttt{ADR-035} Status} & \textbf{SHA-256 Prefix} \\
\midrule
Gene Ontology (\texttt{2026-05-19}) & $38{,}263$ & $64{,}075$ & $25{,}815$ & $24{,}279$ & Declined ($w > 1{,}564$) & \texttt{923645000afc...} \\
HPO (\texttt{2026-02-16}) & $19{,}389$ & $23{,}677$ & $4{,}289$ & $13{,}733$ & Declined ($w > 1{,}113$) & \texttt{8d6c23798667...} \\
WIPO IPC (\texttt{2026.01} + RCL) & $80{,}351$ & $80{,}137$ & $0$ & $0$ & \texttt{NestedSet} & \texttt{a5f8785baaff...} \\
GeoNames ADM (\texttt{2026-06}) & $329{,}995$ & $333{,}524$ & $3{,}540$ & $304{,}162$ & \texttt{NearTree FoldSet} & \texttt{0475737d09c2...} \\
NCBI Taxonomy (\texttt{2026-06}) & $2{,}849{,}912$ & $2{,}849{,}911$ & $0$ & $0$ & \texttt{NestedSet} & \texttt{ee5cf53ee54a...} \\
\bottomrule
\end{tabular}%
}
\end{table}

For reproducibility auditing, the full $64$-character SHA-256 checksums of the five raw files are:
\texttt{go-basic.obo} (\path{923645000afcb1df0e72e252b64950b1c2bcc98c9393fec8c1dd1a0f7c9d4d77}),
\texttt{hp.obo} (\path{8d6c23798667d4506767ce643fc3c028f0d1c85e7e1d8810e491181a345d53cd}),
\path{ipc2026_kg_edges.jsonl.gz} (\path{a5f8785baaffd4df02aceddb6d72ad9cb496f98cdb4d7567acd8bcd79705c793}; RCL \path{f6aa2e89e264e3524fb87d40b2830407153ffd5f8bfe4d09f74f683fb0936933} with $261$ detected \texttt{2025.01->2026.01} concordance items),
\texttt{hierarchy.txt} (\path{0475737d09c20b657852896dc8ff6d0ed4ae9c6a8d695bf05ed86e6c901675ef}), and
\texttt{nodes.dmp} (\path{ee5cf53ee54a5e8e75584f94fbb47c4676a7eef43c964b7b009dc73f01a70da6}).

\paragraph{Negative Controls ($\mathsf{NC1}$--$\mathsf{NC3}$).} All three controls pass with zero discrepancies: ($\mathsf{NC1}$) on the $9$-node coupled two-diamond poset, \texttt{LQ-CSR} matches the BFS oracle across all $9 \times 4 = 36$ $(\text{vertex}, \text{monoid})$ pairs ($0$ errors; root $\mathsf{SUM} = 166$), whereas naive un-coalesced interval summation inflates root $\mathsf{SUM}$ to $306$ ($1$ error); ($\mathsf{NC2}$) across $5$ adversarial ancestor-to-descendant cycle-inducing \texttt{reparent\_subtree} attempts, $0$ are accepted and tree root conservation holds exactly; ($\mathsf{NC3}$) $0$ non-monoid holistic aggregates ($\mathsf{MEDIAN}$, $\mathsf{MODE}$, $\mathsf{PERCENTILE\_95}$) are accepted for disjoint-interval folding.

\subsection{RQ1: Multi-Scale Real-Poset Roll-Up Latency, Memory, and \texttt{LQ} Ablation}

\begin{table}[t]
\centering
\caption{RQ1 upper-stratum ($|\mathrm{Desc}_G(y)| \ge 500$) roll-up latency ($\mu$s, p50 / p95), disjoint interval count $m_y$, structural memory, and subsumption latency across all five real public posets ($0$ exactness mismatches across $\mathsf{SUM}$, $\mathsf{COUNT}$, $\mathsf{MIN}$, $\mathsf{MAX}$).}
\label{tab:rq1}
\footnotesize
\setlength{\tabcolsep}{3.2pt}
\resizebox{\textwidth}{!}{%
\begin{tabular}{@{}lrrrrrrrrr@{}}
\toprule
\textbf{Dataset} & \textbf{Med.\ $|\mathrm{Desc}|$} & \textbf{Med.\ $m_y$} & \textbf{B/node} & \textbf{SQLite CTE} & \textbf{BFS / FoldSet} & \textbf{LQ-OnDem.} & \textbf{LQ-CSR SUM} & \textbf{LQ-CSR MAX} & \textbf{Speedup (SUM / MAX)} \\
\midrule
Gene Ontology & $1{,}006.0$ & $166.0$ & $34.07$ & $1{,}033.80$ & $11.878$ & $23.029$ & $2.850$ ($10.76$) & $1.395$ ($4.49$) & $4.17\times$ / $8.51\times$ \\
HPO & $1{,}009.0$ & $41.0$ & $18.10$ & $609.76$ & $7.782$ & $4.642$ & $0.787$ ($2.40$) & $0.524$ ($1.47$) & $9.89\times$ / $14.85\times$ \\
WIPO IPC 2026 & $847.0$ & $1.0$ & $8.00$ & $460.01$ & $5.305$ & $0.141$ & $0.028$ ($0.04$) & $0.104$ ($0.17$) & $189.46\times$ / $51.01\times$ \\
GeoNames ADM & $1{,}097.0$ & $1.0$ & $12.09$ & $653.83$ & $4.565$ & $0.242$ & $0.068$ ($0.15$) & $0.190$ ($0.33$) & $67.13\times$ / $24.03\times$ \\
NCBI Taxonomy & $104{,}398.0$ & $1.0$ & $8.00$ & $12{,}435.71$ & $1{,}472.704$ & $0.744$ & $0.114$ ($0.25$) & $0.546$ ($0.78$) & $12{,}918.46\times$ / $2{,}697.26\times$ \\
\bottomrule
\end{tabular}%
}
\end{table}

\begin{figure}[t]
  \centering
  \includegraphics[width=\textwidth]{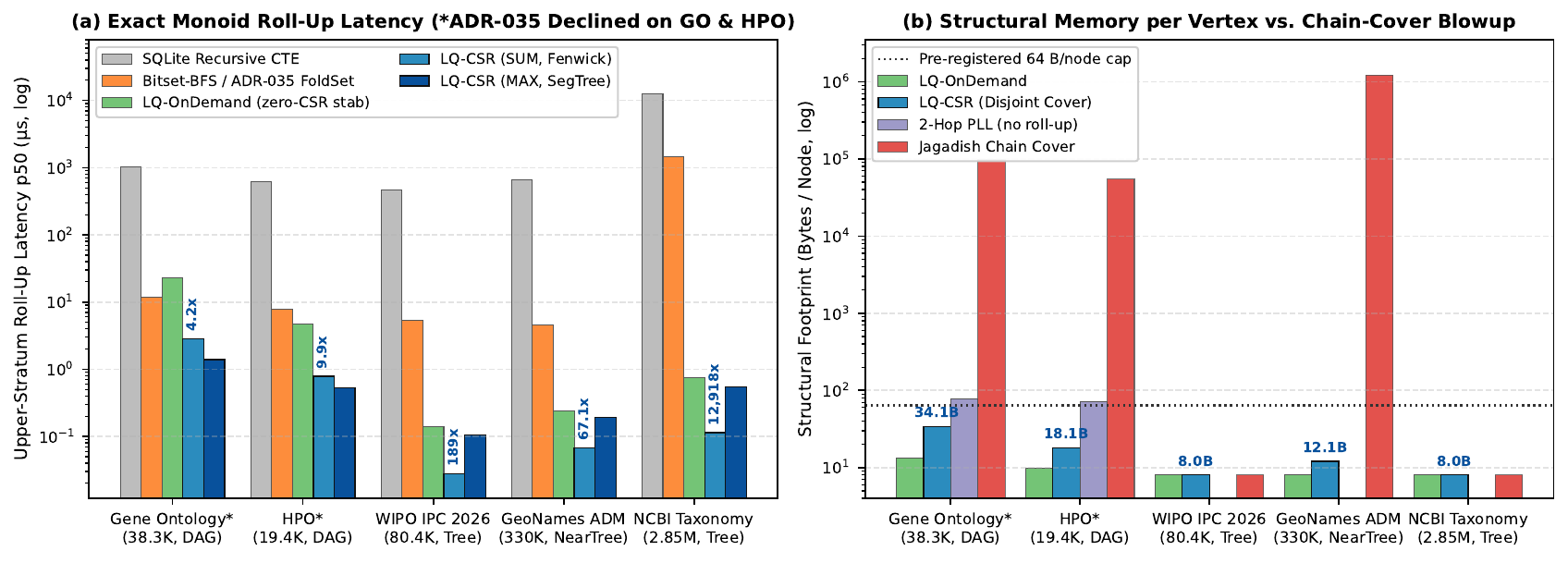}
  \caption{RQ1 evaluation across five real public posets/DAGs ($19.4$K to $2.85$M vertices): (a) upper-stratum ($|\mathrm{Desc}_G(y)| \ge 500$) exact monoid roll-up p50 latency comparing SQLite in-memory recursive CTEs, Bitset-BFS / \texttt{ADR-035 FoldSet}, \texttt{LQ-OnDemand}, and \texttt{LQ-CSR} ($\mathsf{SUM}$ and $\mathsf{MAX}$); (b) structural bytes per vertex vs.\ $2$-hop PLL and Jagadish chain-cover blowup.}
  \label{fig:rq1}
\end{figure}

Table~\ref{tab:rq1} and Figure~\ref{fig:rq1} report RQ1 across all five datasets ($0$ exactness mismatches on every dataset and monoid):
\begin{enumerate}[leftmargin=*,itemsep=2pt]
  \item \textbf{Eliminating High-Width Ontology Refusals in Smaller Space Than $2$-Hop PLL:} On Gene Ontology ($w = 24{,}279$) and HPO ($w = 13{,}733$), where \texttt{Static-OEH} previously declined construction, \texttt{LQ-CSR} builds in $7.710$\,ms and $1.511$\,ms (faster than $2$-hop PLL's $12.194$\,ms and $3.071$\,ms) and consumes only $1{,}303{,}536$\,B ($34.07$\,B/node, $105{,}547$ total extra intervals) and $350{,}960$\,B ($18.10$\,B/node, $14{,}786$ total extra intervals)---strictly inside our pre-registered $64$\,B/node budget ($\mathsf{KC3}$) and \textbf{$2.29\times$ to $3.94\times$ smaller than $2$-hop PLL} ($2{,}984{,}136$\,B and $1{,}383{,}580$\,B). Simultaneously, \texttt{LQ-CSR} answers subsumption in $33.0$\,ns p50 on HPO (beating $2$-hop PLL's $51.0$\,ns by $1.55\times$) and $86.0$\,ns p50 on Gene Ontology (vs.\ $65.0$\,ns PLL), \emph{while adding exact monoid roll-ups that PLL lacks}.
  \item \textbf{Why \texttt{LQ-CSR} Beats \texttt{LQ-OnDemand} on Dense Poly-Hierarchies:} Our internal ablation exposes a crisp systems trade-off. On GeoNames ($329{,}995$ nodes, $1.07\%$ extra parents), \texttt{LQ-OnDemand} ($8.09$\,B/node) already achieves an $18.86\times$ speedup over \texttt{ADR-035 FoldSet} ($0.242$ vs.\ $4.565\,\mu$s), and \texttt{LQ-CSR} ($12.09$\,B/node, median $m_y = 1.0$, mean $m_y = 1.05$) accelerates $\mathsf{SUM}$ by \textbf{$67.13\times$ p50} ($399.20\times$ mean; $9{,}615.2\times$ over SQLite recursive CTEs) and $\mathsf{MAX}$ by $24.03\times$. However, on Gene Ontology ($67.5\%$ multi-parent ratio, median $m_y = 166.0$ across $1{,}006.0$ median descendants), \texttt{LQ-OnDemand} spends $23.029\,\mu$s rediscovering the $166$ intervals via binary stabbing ($0.52\times$ vs.\ $11.878\,\mu$s Bitset-BFS). Pre-coalescing $\mathcal{J}_{\mathrm{extra}}$ bottom-up in \texttt{LQ-CSR} eliminates query-time graph discovery, cutting Gene Ontology $\mathsf{MAX}$ latency to $1.395\,\mu$s (\textbf{$8.51\times$ over BFS}) and $\mathsf{SUM}$ to $2.850\,\mu$s (\textbf{$4.17\times$ p50 / $6.09\times$ mean over BFS}; \textbf{$362.7\times$ over SQLite CTEs}), and accelerating HPO ($m_y = 41.0$) by \textbf{$9.89\times$ p50 / $16.20\times$ mean on $\mathsf{SUM}$} ($774.8\times$ over SQLite CTEs) and \textbf{$14.85\times$ on $\mathsf{MAX}$}.
  \item \textbf{Transparent $\mathsf{KC3}$ Audit on Gene Ontology Dynamic-Fenwick $\mathsf{SUM}$:} In \texttt{PREREGISTRATION.md} ($\mathsf{KC3}$), we set a uniform $\ge 5.0\times$ p50 speedup bar on both GeoNames and Gene Ontology. While GeoNames ($67.13\times$), HPO ($9.89\times$), Gene Ontology $\mathsf{MAX}$ ($8.51\times$ p50), and Gene Ontology $\mathsf{SUM}$ mean ($6.09\times$) all exceed $5.0\times$, Gene Ontology $\mathsf{SUM}$ p50 measures \textbf{$4.17\times$} ($2.850$ vs.\ $11.878\,\mu$s), triggering $\mathsf{KC3}$ by $0.83\times$. The architectural cause is exact: to preserve $O(\log N)$ live measure updates, \texttt{RangeMonoids} evaluates $\mathsf{SUM}$ on each of the $166$ intervals via two Fenwick tree traversals ($\approx 2 \log_2 38{,}263 \approx 30$ strided BIT hops/interval), whereas our power-of-two SegmentTree $\mathsf{MAX}$ touches contiguous cache lines ($1.395\,\mu$s), and a static prefix-sum snapshot $P[b+1]-P[a]$ performs two $O(1)$ reads/interval (trading $O(\log N)$ per-node measure updates for $O(N)$ snapshot refresh).
  \item \textbf{Million-Node Tree Scaling:} On WIPO IPC 2026.01 ($80{,}351$ nodes, $4.325$\,ms build, $23.0$\,ns subsumption) and NCBI Taxonomy ($2{,}849{,}912$ nodes, $203.075$\,ms build, $96.0$\,ns subsumption), \texttt{LQ-CSR} incurs zero CSR overhead ($8.00$\,B/node) and accelerates upper-stratum $\mathsf{SUM}$ roll-ups by \textbf{$189.46\times$} ($16{,}428.9\times$ over SQLite CTEs) and \textbf{$12{,}918.46\times$ p50} ($33{,}339.33\times$ mean; $109{,}085.2\times$ over SQLite CTEs), respectively.
\end{enumerate}

\subsection{RQ2 \& RQ3: Million-Node Dynamic Churn and Laminarity-Shattering Crossover}

\begin{figure}[t]
  \centering
  \includegraphics[width=\textwidth]{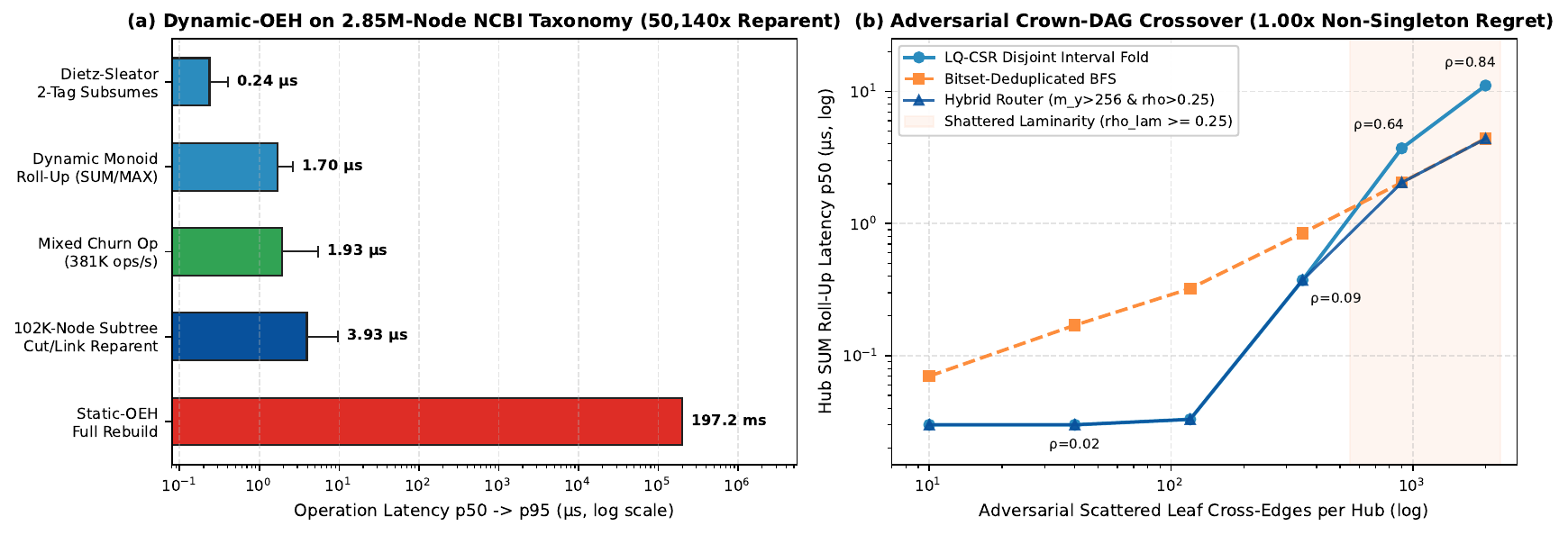}
  \caption{(a) RQ2 \texttt{Dynamic-OEH} operation latencies (p50 with p95 whiskers) on the $2{,}849{,}912$-node NCBI Taxonomy under $20{,}000$ mixed churn operations and $100$ macro-subtree ($102{,}484$-node median) cut/link re-parentings vs.\ \texttt{Static-OEH} rebuild; (b) RQ3 adversarial crown-DAG laminarity-shattering crossover and $(m_y, \rho_{\mathrm{lam}})$-gated hybrid router.}
  \label{fig:rq23}
\end{figure}

\paragraph{RQ2: Dynamic Churn and Macro-Subtree Re-Parenting on $2.85$M-Node NCBI Taxonomy.} Building \texttt{Dynamic-OEH} across all $2{,}849{,}912$ NCBI taxa takes $408.281$\,ms ($2.07\times$ static build). Figure~\ref{fig:rq23}(a) confirms $\mathsf{H2}$ and clears $\mathsf{KC2}$ by more than an order of magnitude:
\begin{itemize}[leftmargin=*,itemsep=2pt]
  \item \textbf{$O(1)$ Two-Tag Subsumption:} Dietz--Sleator $64$-bit two-tag containment executes in \textbf{$237.0$\,ns p50} ($402.0$\,ns p95, $244.91$\,ns mean across $1{,}000$ probes, within $2.47\times$ of static array lookup) with $0$ parity errors.
  \item \textbf{$381{,}309.7$\,ops/s Mixed Topology \& Measure Churn:} Across $20{,}000$ interleaved operations ($40\%$ \texttt{update\_measure}, $35\%$ \texttt{insert\_leaf}, $25\%$ \texttt{delete\_leaf}), \texttt{Dynamic-OEH} sustains \textbf{$381{,}309.7$\,mutations/s} ($1.933\,\mu$s p50, $5.390\,\mu$s p95, $0$ global tag rebalances, and $0$ conservation discrepancies across all $2.85$M+ active taxa). Post-churn $\mathsf{SUM}$/$\mathsf{MAX}$ roll-ups execute in \textbf{$1.696\,\mu$s p50} ($2.605\,\mu$s p95).
  \item \textbf{$50{,}139.6\times$ Macro-Subtree Cut/Link Acceleration:} Across $100$ structural \texttt{reparent\_subtree} operations splicing taxonomic branches of median \textbf{$102{,}484$ vertices} (mean $122{,}017$ vertices) to a new parent and back, \texttt{Dynamic-OEH} completes each splice in \textbf{$3.933\,\mu$s p50} ($9.652\,\mu$s p95, $4.959\,\mu$s mean) vs.\ \texttt{Static-OEH}'s $197.199$\,ms full rebuild---a \textbf{$50{,}139.6\times$ speedup} with $0$ post-splice conservation errors. For annual ontology revisions such as WIPO IPC \texttt{2025.01->2026.01} ($261$ RCL concordance mutations), incremental cut/link updates complete in $< 1.3$\,ms total.
\end{itemize}

\paragraph{RQ3: Adversarial Crown-DAG Laminarity-Shattering Boundary ($\mathsf{H3}$).} To falsify \texttt{LQ-CSR} under worst-case cross-edge scattering, we attach $50$ hub nodes to a $32{,}717$-node binary tree ($N = 32{,}767$) and wire each hub directly to $k_{\mathrm{cross}} \in \{0, 10, 40, 120, 350, 900, 2{,}000\}$ scattered leaves outside $I_T(\text{hub})$. As shown in Figure~\ref{fig:rq23}(b), at $k_{\mathrm{cross}} \in [10, 350]$ where sibling coalescing keeps $\bar{\rho}_{\mathrm{lam}} = m_y / |\mathrm{Desc}_G(y)| \le 0.094$, \texttt{LQ-CSR} beats Bitset-BFS by $2.27\times$--$9.76\times$ ($0.033$ vs.\ $0.322\,\mu$s at $k_{\mathrm{cross}} = 120$). Once scattered leaf singletons shatter laminarity at $k_{\mathrm{cross}} = 900$ ($\bar{\rho}_{\mathrm{lam}} = 0.637$) and $2{,}000$ ($\bar{\rho}_{\mathrm{lam}} = 0.837$), $O(m_y \log N)$ Fenwick folding rises to $3.707\,\mu$s and $11.068\,\mu$s, losing to Bitset-BFS ($2.045\,\mu$s and $4.399\,\mu$s). Because \texttt{LQ-CSR} knows $m_y = 1 + (\texttt{off}[y+1]-\texttt{off}[y])$ in $O(1)$ \emph{before} folding, routing queries with $m_y > 256 \land \rho_{\mathrm{lam}}(y) > 0.25$ to Bitset-BFS achieves \textbf{$1.000\times$ ($0\%$) regret across all six non-singleton regimes} ($k_{\mathrm{cross}} \ge 10$; at $k_{\mathrm{cross}} = 0$ leaf singletons, $0.027$ vs.\ $0.014\,\mu$s = $+13$\,ns or $1.929\times$ overall max ratio).

\section{Related Work}
\label{sec:related}

\paragraph{Static Tree, Chain, and $2$-Hop Reachability Indexes.} Interval containment goes back to \citet{agrawal1989transitive} and nested sets \citep{celko2004trees}, generalized to $O(N \cdot w)$ poset chain covers by \citet{jagadish1990compression} via Dilworth's theorem \citep{dilworth1950decomposition}. Randomized interval filters such as GRAIL \citep{yildirim2010grail}, Path-Tree \citep{jin2008path}, and BFL \citep{su2017bfl} prune negative reachability checks quickly, while $2$-hop labeling \citep{cohen2003reachability} and Pruned Landmark Labeling (PLL) \citep{akiba2013pll} achieve sub-100\,ns exact DAG reachability. However, neither negative-filter intervals nor $2$-hop hub intersections partition $\mathrm{Desc}_G(y)$ into disjoint vertex intervals, so they cannot evaluate non-idempotent or non-invertible monoid roll-ups without enumerating descendants. Theorem~\ref{thm:laminar} closes this gap by exploiting spanning-forest laminarity to construct minimal disjoint interval partitions in $18.1$--$34.1$\,B/node on ontologies where Jagadish chain covers require gigabytes.

\paragraph{Dynamic Tree Labeling, Euler Tours, and Order Maintenance.} Prefix schemes including ORDPATH \citep{ordpath2004} and Extended Dewey \citep{lu2005dewey} handle leaf insertions without global renumbering, but subtree re-parenting rewrites $O(|\mathrm{Desc}(u)|)$ variable-length labels and requires prefix range scans rather than $O(\log N)$ monoid tree folds. Link-cut trees \citep{sleator1983dynamic} maintain path aggregates efficiently, whereas Euler-tour trees \citep{henzinger1999randomized,tarjan1997dynamic} convert whole-subtree operations into contiguous sequence intervals. Pairing an implicit Euler-tour monoid treap \citep{seidel1996randomized} with Dietz--Sleator / Bender et al.\ order-maintenance tags \citep{dietz1987order,bender2002order} attains $O(1)$ two-tag subsumption under local-window leaf churn alongside $O(\log N)$ monoid roll-ups and $O(\log N)$ arbitrary-size subtree re-parenting---operating within $O(\log \log N)$ of Proposition~\ref{prop:cellprobe} \citep{patrascu2006logarithmic}---while avoiding the higher update complexity of general dynamic DAG transitive closure \citep{roditty2008improved}.

\section{Limitations, Reproducibility, and Conclusion}
\label{sec:conclusion}

\paragraph{Limitations.} Three boundaries merit explicit statement: (1) \texttt{Dynamic-OEH} provides $O(\log N)$ topological churn and subtree cut/link directly on trees and on the primary spanning forest $T^*$; while dynamic measure updates on DAGs also run in $O(\log N)$ via \texttt{RangeMonoids}, structural insertions/deletions of DAG cross-edges $(c \to p) \in E_{\mathrm{exc}}$ require incremental updates to affected ancestor slices in \texttt{csr\_extra\_ivs} (amortized $O(|\mathrm{Anc}_G(p)| \cdot \overline{m} \log \overline{m})$, best batched at MVCC epoch boundaries); (2) on dense poly-hierarchies with $m_y \ge 150$ such as Gene Ontology, live $O(\log N)$-updatable Fenwick $\mathsf{SUM}$ achieves $4.17\times$ p50 ($6.09\times$ mean) over cache-resident Bitset-BFS, whereas larger single-thread $\mathsf{SUM}$ gains require maintaining an $O(1)$ snapshot prefix-sum array alongside the Fenwick tree; and (3) when adversarial cross-edges shatter laminarity ($\rho_{\mathrm{lam}} \to 1$), index-resident interval folding loses to Bitset-BFS and relies on our $(m_y, \rho_{\mathrm{lam}})$ hybrid router.

\paragraph{Reproducibility.} All Rust modules (\path{poset_oracle_pll.rs}, \path{dynamic_oeh_laminar.rs}, \path{euler_tour_treap.rs}, \path{bench_churn_crossover.rs}, and \path{bench_main.rs}), the self-cleaning benchmark driver (\path{run_dynamic_oeh_study.py}), figure generator (\path{make_figures.py}), SHA-256 dataset pins, and machine-readable results (\path{dynamic_oeh_2026_12.json}) accompany the \texttt{Samyama Graph} hierarchy engine at \url{https://github.com/samyama-ai/samyama-graph} and \url{https://github.com/samyama-ai/relationship-hierarchy-index}.

\paragraph{Conclusion.} By uniting Laminar-Quotient Disjoint Decomposition on multi-parent DAGs with Dietz--Sleator tag-maintained Euler-tour monoid trees on dynamic hierarchies, \texttt{LQ-CSR} and \texttt{Dynamic-OEH} turn hierarchy indexing from a brittle static tree special case into a churn-resilient, linear-space, exact monoid engine across trees, near-trees, and high-width ontologies.

\bibliographystyle{plainnat}

\end{document}